\documentclass[letterpaper,journal]{IEEEtran}
\usepackage[T1]{fontenc}
\usepackage{amsmath}
\usepackage{booktabs}
\usepackage{graphicx}
\usepackage{cite}
\usepackage{xurl}
\usepackage[hidelinks,pdfusetitle]{hyperref}
\usepackage{microtype}
\newcommand{\systemname}{MobiDraft-DiT}
\DeclareRobustCommand{\mobidraft}{\mbox{\fontshape{it}\selectfont\systemname}}
\newcounter{paperalgorithm}
\begin{document}

\title{\mobidraft{}: Speculative Decoding for Diffusion Transformers on Mobile SoCs}
\author{Tianen~Song, Xiao~Zhang, Yan~Li, Mengbai~Xiao, and Dongxiao~Yu}
\maketitle

\begin{abstract}
  On mobile systems-on-chip (SoCs), text-to-image generation with diffusion transformers (DiTs) incurs high latency.
  Speculative decoding can reduce this latency by drafting several denoising steps ahead and running the full target model on multiple latent representations in parallel to verify the drafts.
  On mobile SoCs, however, conventional speculative decoding performs redundant verification and leaves the GPU idle during denoising.
  We present \mobidraft{}, a speculative decoding framework for diffusion transformers on mobile SoCs.
  \mobidraft{} uses risk-based selective verification to choose which denoising steps to verify and reuses cached residuals to reduce verification computation.
  Its three-phase strategy schedules drafting and direct cached sampling to minimize total denoising cost.
  \mobidraft{} schedules GPU drafting and NPU verification graphs to overlap and uses shared buffers to exchange latent representations and hidden states.
  On the SM8650, \mobidraft{} achieves up to a $2.96\times$ denoising speedup over Target-only in MNN-Diffusion and ONNX Runtime, with comparable generation quality.
  On the SM8750, it denoises a $256\times256$ image in 1.88\,s using 100-step PixArt-$\Sigma$ with a classifier-free guidance scale of~1.
\end{abstract}

\begin{IEEEkeywords}
  Diffusion transformers, speculative decoding, mobile systems-on-chip, heterogeneous computing.
\end{IEEEkeywords}

\section{Introduction}
\label{sec:introduction}

\IEEEPARstart{D}{iffusion} models are used for text-to-image generation~\cite{rombach_latent_2022}, image editing~\cite{meng_sdedit_2022}, and video generation~\cite{ho_video_diffusion_2022}.
Running text-to-image diffusion models on mobile SoCs enables offline generation and keeps users' privacy-sensitive prompts and generated images on the device.
Conventional diffusion sampling starts from random noise and progressively removes it over a sequence of steps to generate an image~\cite{rombach_latent_2022}.
Early work on mobile diffusion focuses on U-Net-based models, with systems such as SnapFusion~\cite{li_snapfusion_2023} and MobileDiffusion~\cite{zhao_mobilediffusion_2024} reducing latency by lowering the computational cost per denoising step and training models to generate images in fewer steps.

Diffusion transformers (DiTs)~\cite{peebles_dit_2023} scale effectively with model size and image token count and achieve higher image generation quality than earlier U-Net-based diffusion models.
This architecture is used in text-to-image models such as PixArt-$\alpha$~\cite{chen_pixart_2024} and Hunyuan-DiT~\cite{li_hunyuan_dit_2024}.
Inference frameworks such as MNN-Diffusion~\cite{alibaba_mnn_diffusion}, stable-diffusion.cpp~\cite{leejet_stable_diffusion_cpp}, and ONNX Runtime~\cite{ort_qnn_ep} support on-device diffusion inference.
On mobile SoCs, DiT denoising is computationally expensive because the sampler needs a new noise prediction from the DiT at each step to update the latent representation.
DiT denoising latency therefore depends on both the computational cost of each forward pass through the Transformer denoiser and the number of denoising steps.

\begin{figure*}[t]
  \centering
  \includegraphics[width=0.90\textwidth]{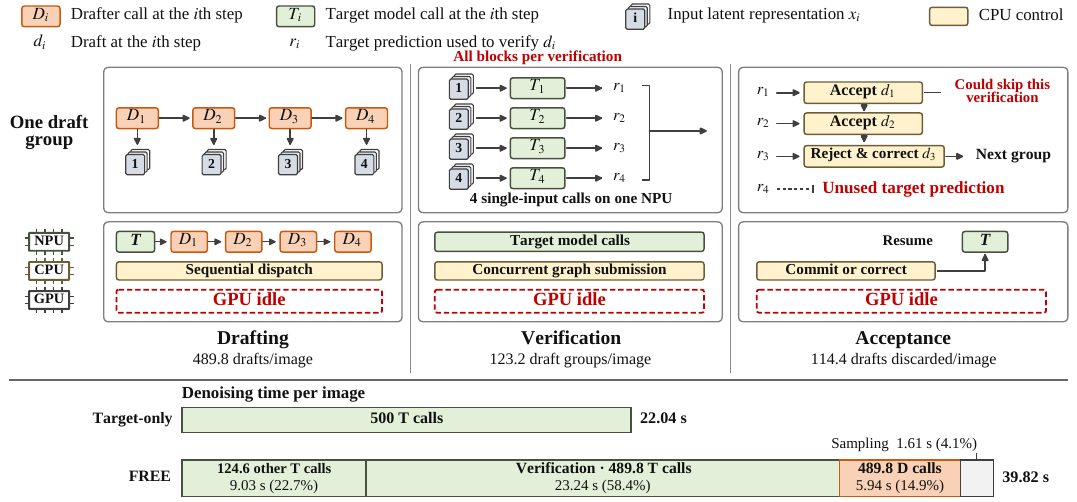}
  \caption{FREE~\cite{wen_free_2025} on Snapdragon 8 Gen 3.
    Rejecting $d_3$ leaves the target prediction $r_4$ unused.
    Bars show mean denoising time per image (PixArt-$\alpha$, $256\times256$, 500 steps, CFG~1).}
  \label{fig:intro-challenges}
\end{figure*}

Prior work explores speculative decoding to accelerate diffusion sampling~\cite{anari_parallel_2025,bortoli_accelerated_2025,hu_autospeculation_2025,wen_free_2025}.
By verifying multiple drafts in parallel, speculative decoding can advance several denoising steps in a single verification round.
Fig.~\ref{fig:intro-challenges} illustrates this approach using our deployment of FREE~\cite{wen_free_2025} on a mobile SoC.
At each drafting step, a lightweight drafter predicts noise, and the sampler uses that prediction to generate a draft.
The draft from the current step serves as input to the next drafting step, allowing the drafter to generate several drafts in sequence.
For parallel verification, the target model processes multiple latent representations, one per denoising step, and produces a target prediction for each.
The sampler uses the draft and target predictions to accept or reject drafts in order.
At the first rejection, it corrects the rejected draft, discards the later drafts, and resumes denoising from the corrected latent representation.

However, on mobile SoCs, speculative decoding for diffusion models can increase denoising latency.
Fig.~\ref{fig:intro-challenges} illustrates two problems in our deployment of FREE on Snapdragon 8 Gen 3.
\textbf{(1) Redundant verification.} In parallel verification, FREE computes a target prediction for each draft.
Target predictions for drafts after the first rejection go unused, and every verification pass runs all blocks of the target model.
In our deployment, parallel verification accounts for 58.4\% of the denoising time.
\textbf{(2) GPU underutilization.} The neural processing unit (NPU) runs drafting and verification in sequence, leaving the GPU idle throughout denoising.
Our core idea is to reduce redundant verification by verifying selected drafts one at a time and running only a subset of the target model's blocks between full-model refreshes.
We also address GPU underutilization by distributing the denoising workload across the GPU and NPU.
Putting this approach into practice poses two challenges.

\noindent\textbf{Which drafts need verification, and which blocks of the target model must run to verify them?}
We find that the draft acceptance rate varies substantially over the course of denoising.
For PixArt-$\alpha$ at CFG~1.5, mean draft acceptance is 88.4\% and 82.7\% over the first three quarters of the 500- and 250-step denoising trajectories, respectively.
Where acceptance is high, verifying every draft adds computation for relatively few corrections.
We can therefore skip verification at selected steps in these intervals.
The challenge is to determine which denoising steps require verification.
Skipping a check at the wrong step can delay the detection of a rejected draft and increase recovery costs, and verifying too often can erase the latency savings.
The effect of reusing cached residuals also varies across blocks.
Fig.~\ref{fig:motivation-layer-cache} shows that, for some block pairs, reusing residuals across denoising steps yields a target prediction close to that of the full target model.
To reduce the cost of each verification, we must identify the blocks whose residuals can be reused.

\noindent\textbf{How can GPU execution benefit the overall denoising process?}
In our deployment, a target model call takes about 4.7 times as long on the GPU as on the NPU across the two PixArt models (Table~\ref{tab:soc-graph-timing}).
Running GPU work in series with NPU work can therefore put slower GPU operations on the critical path and delay denoising.
The challenge is to decide which tasks to assign to each processor and to keep data exchange and synchronization overhead below the time saved by parallel execution.

We present \mobidraft{}, a framework for speculative decoding in diffusion transformers on mobile SoCs.
Lightweight Verification for Three-Phase Denoising (Section~\ref{sec:algorithm}) reduces both the number and cost of checks.
Risk-based selection identifies which denoising steps to verify, and feature caching reuses intermediate residuals to bypass blocks during verification.
Our three-phase strategy changes how drafts are generated as denoising progresses and stops drafting when direct cached sampling is faster.
Graph-Level GPU--NPU Co-Execution (Section~\ref{sec:system}) uses the otherwise idle GPU to draft while the NPU verifies.
During cache refreshes, the GPU can also draft ahead.
The runtime exchanges latent representations and hidden states through shared buffers and converts hidden-state formats on the GPU.

The main contributions are summarized as follows.

\begin{itemize}
  \item We address redundant verification and GPU underutilization, two bottlenecks in speculative decoding for diffusion transformers on mobile SoCs.

  \item We design \mobidraft{} around two components.
    Lightweight Verification for Three-Phase Denoising determines which steps to verify and which blocks to recompute during verification.
    Graph-Level GPU--NPU Co-Execution overlaps GPU drafting with NPU verification and exchanges latent representations and hidden states through shared buffers to reduce communication overhead.

  \item We conduct extensive experiments on real-world testbeds, SM8650 \& SM8750, to demonstrate the effectiveness of the proposed \mobidraft{}.
    On the SM8650, \mobidraft{} achieves up to a $2.96\times$ denoising speedup over Target-only baselines in MNN-Diffusion and ONNX Runtime while maintaining comparable generation quality.
    In particular, \mobidraft{} denoises a $256\times256$ image in 1.88\,s on the SM8750 using 100-step PixArt-$\Sigma$ at CFG~1.
\end{itemize}

\begin{figure}[!t]
  \centering
  \includegraphics[width=\linewidth,trim={0bp 2bp 0bp 3bp},clip]{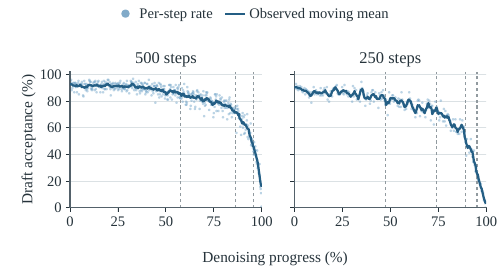}
  \caption{Draft acceptance rate for PixArt-$\alpha$ at CFG~1.5 across 2K calibration inputs.
    Vertical dashes mark segment boundaries fitted to acceptance probabilities under reflection maximal coupling (RMC)~\cite{bortoli_accelerated_2025}.}
  \label{fig:motivation-acceptance}
\end{figure}

\section{Background and Motivation}
\label{sec:background}

\subsection{Drafting and Verification Costs in Speculative Decoding}
\label{sec:bg-speculative}

Given the limited computing resources on a mobile SoC, we first examine whether all the computation used to verify drafts is necessary.
In FREE~\cite{wen_free_2025}, the target model ($T$) computes a target prediction for every draft (Fig.~\ref{fig:intro-challenges}).
ASDSV~\cite{zhou_asdsv_2025} exploits correlations across denoising steps to verify only the first and last drafts in each draft group.
This suggests that verifying every draft can introduce redundant computation in speculative decoding for diffusion models.

We track draft acceptance over the course of denoising using the same drafter, a lightweight prediction head based on the recurrent architecture of FREE~\cite{wen_free_2025}.
In the 500-step run, the mean first-visit acceptance rate falls from 91.4\% over the first 10\% of denoising steps to 45.8\% over the last 10\% (Fig.~\ref{fig:motivation-acceptance}).
In the 250-step run, the corresponding rates are 87.8\% and 26.7\%.
These results suggest verifying fewer drafts where acceptance is high and prioritizing verification where acceptance is low.
Skipping verification can leave drafts that fail the acceptance test undetected, and we find that acceptance probabilities from calibration requests at similar points in denoising can help select which steps to verify in new requests (Section~\ref{sec:verification-positions}).

\begin{figure}[!t]
  \centering
  \includegraphics[width=\linewidth]{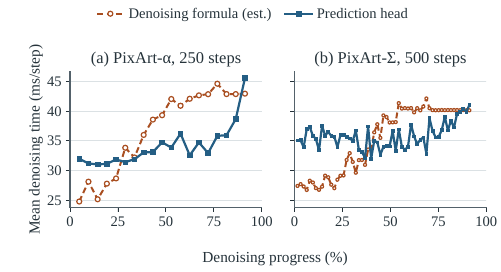}
  \caption{Mean denoising time per step at $256\times256$ and CFG~1.5.
    Times are estimated for the DDPM formula and measured on the device for the prediction head.}
  \label{fig:motivation-drafter-regimes}
\end{figure}

Skipping verification can save a verifier call, but the draft itself still takes time to generate.
We compare the DDPM formula and the prediction head by their mean denoising time per step within each refresh interval, including drafting, verification, and recovery after rejection.
Early in denoising, the current latent representation $x_n$ is mostly noise.
At DDPM timestep $t$, the sampler can therefore use $\sqrt{1-\bar\alpha_t}\,x_n$ as its noise estimate and generate a draft without running the prediction head.
The formula gives a lower denoising time per step in the early refresh intervals (Fig.~\ref{fig:motivation-drafter-regimes}).
As the noise level falls, the formula estimates the remaining noise less accurately, so its drafts are rejected more often.
The prediction head is faster in many of the middle and later refresh intervals.
As draft acceptance falls near the end, the savings from drafting shrink.
In the final intervals of our profile, direct cached sampling is faster than continuing to draft and verify (Section~\ref{sec:profiling}).

\begin{figure}[!tb]
  \centering
  \includegraphics[width=0.90\linewidth,trim={0bp 0bp 0bp 15bp},clip]{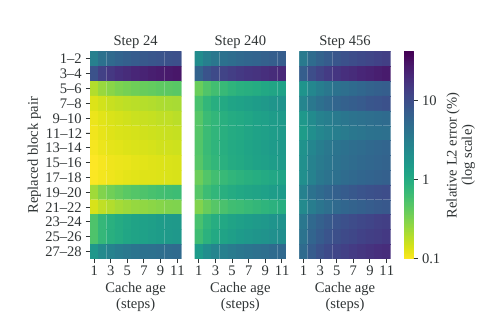}\par
  \caption{Relative $L_2$ error in the noise prediction when one block pair reuses its residual from the last refresh.
    Cache age counts steps since the refresh indicated above each panel.}
  \label{fig:motivation-layer-cache}
\end{figure}

Feature caching methods such as DeepCache~\cite{ma_deepcache_2024}, FORA~\cite{selvaraju_fora_2024}, DBCache~\cite{cache_dit_dbcache_design}, and DiCache~\cite{bu_dicache_2026} reduce denoising computation by reusing intermediate features across steps.
For draft verification, the question is how much reusing a cached feature changes the target prediction.
Fig.~\ref{fig:motivation-layer-cache} shows that, at the same step after a refresh, reusing the cached residual of blocks 13--14 in PixArt changes the final noise prediction much less than reusing that of blocks 3--4.
This suggests that a verifier can skip some blocks with little change to its noise prediction.

\begin{figure}[!tb]
  \centering
  \includegraphics[width=\linewidth,trim={0bp 90bp 0bp 16bp},clip]{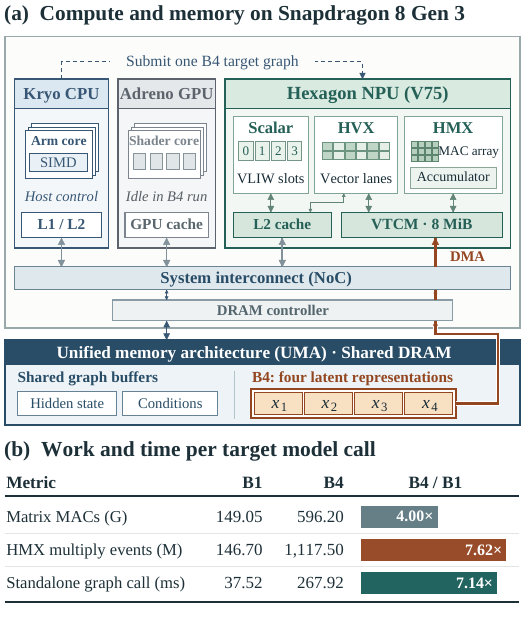}\par
  \caption{Compute and memory on Snapdragon 8 Gen 3.}
  \label{fig:motivation-soc-execution}
\end{figure}

\begin{figure*}[t]
  \centering
  \includegraphics[width=\linewidth]{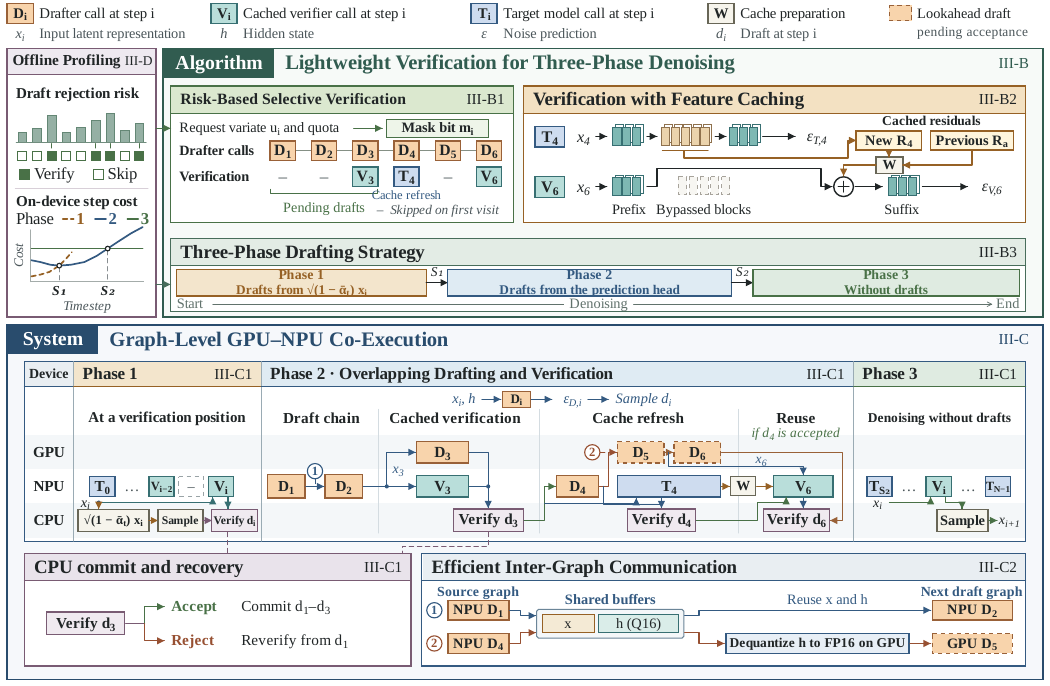}
  \caption{Overview of \mobidraft{}.
    Offline profiling guides the choice of verification steps and phase boundaries, and the runtime overlaps GPU drafting with NPU verification.}
  \label{fig:design-overview}
\end{figure*}

\subsection{Drafting and Verification on a Mobile SoC}
\label{sec:bg-soc}

On Snapdragon 8 Gen 3, the CPU dispatches graphs to the Hexagon NPU and the Adreno GPU.
As Fig.~\ref{fig:motivation-soc-execution} shows, the processors access shared DRAM through the system interconnect~\cite{chen_characterizing_2025}, so graphs on different processors can exchange latent representations and hidden states through shared buffers.

In Fig.~\ref{fig:intro-challenges}, FREE submits separate single-input target-model calls concurrently.
Each input is the latent representation for one denoising step in the draft group.
We also test a batch-four graph that processes four inputs in a single call.
In an NPU replay with the same four inputs, one batch-four call (B4) takes 279.62\,ms, and four sequential batch-one calls (B1) take 173.42\,ms in total.
In a separate profile, batching quadruples the logical matrix MAC count but increases the number of HMX multiply events by a factor of 7.62 (Table~\ref{tab:soc-npu-batching}).
These timings favor single-input calls for verification on this NPU.

FREE leaves the GPU idle during denoising (Fig.~\ref{fig:intro-challenges}).
We keep the target model and cached verifier on the NPU because both graphs take substantially longer on the GPU in our deployment.
In a 500-step PixArt-$\alpha$ profiling run with both processors active (Table~\ref{tab:soc-graph-timing}), the drafter averages 14.6\,ms per call on the GPU and the P8S6 verifier averages 15.4\,ms per call on the NPU.
The two calls use the same input latent representation and take similar amounts of time, so GPU drafting can overlap with NPU verification.
The CPU applies the acceptance test once both the sampled draft and the target prediction are ready.

A full target-model call on the NPU averages 47.5\,ms, giving the GPU more time to draft ahead during a cache refresh.
To start the next step, the GPU needs both the current draft and the hidden state from the NPU drafter.
The time spent waiting for these inputs and converting the hidden state reduces the portion of the refresh available for drafting.

\begin{table}[!tb]
  \centering
  \caption{Standalone target model calls on the NPU at batch sizes one (B1) and four (B4).}
  \label{tab:soc-npu-batching}
  \small
  \begin{tabular*}{\linewidth}{@{}l@{\extracolsep{\fill}}rrr@{}}
    \toprule
    Metric                  & B1     & B4       & B4/B1        \\
    \midrule
    Matrix MACs (G)         & 149.05 & 596.20   & $4.00\times$ \\
    HMX multiply events (M) & 146.70 & 1,117.50 & $7.62\times$ \\
    Graph call time (ms)    & 37.52  & 267.92   & $7.14\times$ \\
    \bottomrule
  \end{tabular*}
\end{table}

\begin{table}[!tb]
  \centering
  \caption{Mean wall time (ms) per single-branch call on Snapdragon 8 Gen 3 ($256\times256$, 120 text tokens).
    $V$ runs the first eight and last six blocks (P8S6).}
  \label{tab:soc-graph-timing}
  \small
  \begin{tabular*}{\linewidth}{@{}l@{\extracolsep{\fill}}lrrr@{}}
    \toprule
    Model           & Backend   & Drafter $D$    & Verifier $V$   & Target $T$ \\
    \midrule
    PixArt-$\alpha$ & NPU W8A16 & 2.85           & \textbf{15.39} & 47.47      \\
                    & GPU FP16  & \textbf{14.57} & 90.69          & 222.49     \\
    \midrule
    PixArt-$\Sigma$ & NPU W8A16 & 2.89           & \textbf{14.53} & 47.99      \\
                    & GPU FP16  & \textbf{14.81} & 90.24          & 225.66     \\
    \bottomrule
  \end{tabular*}
\end{table}

\section{Design of {\normalfont\mobidraft{}}}
\label{sec:design}

\subsection{Overview of \mobidraft{}}
\label{sec:overview}

Fig.~\ref{fig:design-overview} shows how \mobidraft{} reduces the computation required to verify drafts and overlaps the remaining verification with drafting on a mobile SoC.

\noindent\textbf{Lightweight Verification for Three-Phase Denoising.}
Draft acceptance varies over denoising, so \mobidraft{} adjusts how often it verifies drafts.
In Phase~1, it drafts with a DDPM noise estimate and selects verification steps within each refresh interval using a rejection-risk budget.
In Phase~2, it drafts with a prediction head and uses rejection risk to select verification steps under a fixed quota per refresh interval.
Before denoising begins, these selections form a first-visit verification mask for each request.
Between cache refreshes, the cached verifier $V$ uses residuals to bypass intermediate blocks.
In Phase~3, the sampler draws samples directly from the predictions of $V$ at ordinary steps and of the full target model $T$ at cache refreshes and the final step.
Offline profiling uses rejection risks and on-device timings to choose the two phase boundaries $S_1$ and $S_2$ (Section~\ref{sec:profiling}).

\noindent\textbf{Graph-Level GPU--NPU Co-Execution.}
At a selected verification step in Phase~2, the GPU can draft while the NPU runs $V$ from the same latent representation.
At a cache refresh, the NPU first generates the current draft, then runs $T$ while the GPU uses the draft's hidden state to draft successors.
If the CPU accepts the current draft, the runtime can reuse the successors and applies the same first-visit verification mask.
On rejection, it discards the successors and uses $T$'s prediction to correct the current draft.
Consecutive NPU drafts that skip verification reuse the buffers for latent representations and hidden states directly.
When drafting switches processors, the graphs share buffers and the GPU converts the hidden state to the receiving graph's format.

\subsection{Lightweight Verification for Three-Phase Denoising}
\label{sec:algorithm}

\mobidraft{} reduces both the number of drafts verified and the cost of obtaining each target prediction.
The same schedule governs both execution backends.

\subsubsection{Risk-Based Selective Verification}
\label{sec:verification-positions}

\begin{figure}[!tb]
  \centering
  \includegraphics[width=\linewidth]{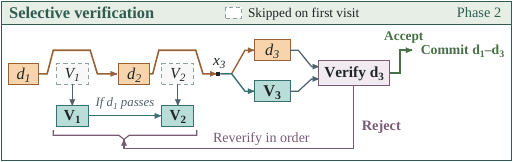}
  \caption{Selective verification in Phase~2.
    Acceptance at step~3 commits the pending drafts.
    Rejection triggers verification in order from the first pending draft.}
  \label{fig:selective-verification}
\end{figure}

Our risk-based selective verification policy uses estimated draft rejection risk to decide which denoising steps to verify.
In the Phase~2 example in Fig.~\ref{fig:selective-verification}, the sampler skips verification on its first visit to steps 1 and 2.
Each draft becomes the input latent representation for the next step.
The sampler keeps both drafts pending and retains their inputs in case it needs to verify them later.
At step~3, the prediction head $D$ and the cached verifier $V_3$ both read $x_3$.
The sampler generates $d_3$ from the drafter's prediction and tests it against the target prediction.
If $d_3$ is accepted, the sampler commits all three drafts, saving the verifier calls at steps 1 and 2.
If $d_3$ is rejected, verification starts at $d_1$ because correcting an earlier draft changes the input to the next step.
For example, if $d_1$ passes but $d_2$ is rejected, the sampler keeps $d_1$, corrects $d_2$, and discards $d_3$ so that drafting resumes from the corrected latent representation.

Within each refresh interval, Phase~1 determines both how many steps to verify and which ones to select.
In Phase~2, a fixed quota sets the number of verification steps, and the policy selects their positions.
For proposer $P$ at denoising step $n$, let $\mathcal L_{P,n}$ contain the calibrated log acceptance probabilities (Section~\ref{sec:profiling}).
Given the request's acceptance draw $u_n$, we estimate the rejection risk as the fraction of those values below $\log u_n$.
\[
  r_{P,n}=\frac{1}{|\mathcal L_{P,n}|}\sum_{\ell\in\mathcal L_{P,n}}\mathbf 1\{\ell<\log u_n\}.
\]

\begin{figure}[!t]
  \centering
  \includegraphics[width=\linewidth]{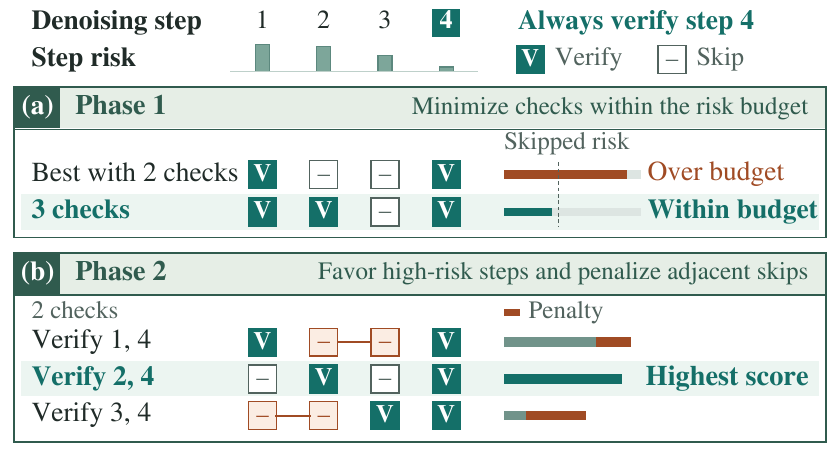}
  \caption{Risk-based selective verification for four illustrative denoising steps.
    The dashed line in (a) marks the risk budget.
    Orange bar segments in (b) show the penalty for adjacent skips.}
  \label{fig:verification-schedule-example}
\end{figure}

Both phases verify the last ordinary step before each refresh and allow at most two consecutive skips.
In Phase~1, we use a risk budget to decide how many steps to verify and which ones to select for drafts from the DDPM noise estimate $A$.
Let $\mathcal O$ be the set of ordinary steps in a refresh interval and $\rho$ the risk budget per ordinary step.
We choose the smallest valid set $M\subseteq\mathcal O$ such that the sum of the estimated rejection risks at skipped steps satisfies
\[
  \sum_{n\in\mathcal O\setminus M}r_{A,n}\leq \rho|\mathcal O|.
\]
Among sets of the same size, we prefer lower total skipped risk, then earlier verification steps.

In Phase~2, the configuration fixes the verification quota for each refresh interval.
We select the set of steps with the highest score among valid sets of that size.
The score sums the rejection risks of selected steps and subtracts the product of the risks for each adjacent pair of skipped steps.
This penalty discourages skipping two adjacent high-risk steps while allowing consecutive skips at a smaller cost when either step has low rejection risk.

\begin{figure}[!t]
  \par\smallskip\noindent
  \begin{minipage}{\linewidth}
    \refstepcounter{paperalgorithm}\label{alg:denoising}
    \small\hrule\smallskip
    \textbf{Algorithm \thepaperalgorithm. Three-phase speculative decoding}\par
    \smallskip\hrule\smallskip
    \footnotesize\raggedright
    \addtolength{\baselineskip}{0.7pt}
    \textbf{Input} Initial latent representation $x_0$, $N$-step DDPM schedule, cache refresh steps $F$ with boundaries $S_1,S_2\in F$, calibration profiles, budget coefficient $\rho$, Phase~2 quotas, noise $\xi$, and acceptance draws $u$.
    State $z=(x,h)$ holds the latent representation and hidden state.
    $C$ is the cache.
    A draft record stores the sample, proposal mean, and next state.

    \newcommand{\stepLine}[2]{\item\hspace*{#1em}#2}
    \begin{list}{\scriptsize\arabic{enumi}}{%
      \usecounter{enumi}
      \setlength{\leftmargin}{1.5em}
      \setlength{\labelwidth}{1.05em}
      \setlength{\labelsep}{.45em}
      \setlength{\itemsep}{0pt}
      \setlength{\parsep}{0pt}
      \setlength{\topsep}{2pt}
    }
      \stepLine{0}{Build mask $m$ for $D$ from quotas and per-step risks.}
      \stepLine{0}{Replace the Phase~1 bits using the risk budget for $A$.}
      \stepLine{0}{Set $m_n=0$ for $n\ge S_2$ without reallocating checks.}
      \stepLine{0}{$(z_1,C)\gets\mathsf{SampleAndRefresh}_T(x_0,0,\xi_0)$}
      \stepLine{0}{$n\gets 1,\quad Q\gets [\,]$}
      \stepLine{0}{\textbf{while} $n<S_2$ \textbf{do}}
        \stepLine{1}{\textbf{if} $n\le S_1$: $P\gets A$ \hfill\textit{Phase~1}}
        \stepLine{1}{\textbf{else}: $P\gets D$ \hfill\textit{Phase~2}}
        \stepLine{1}{$d_n\gets\mathsf{Propose}(P,z_n,n,\xi_n)$}
        \stepLine{1}{Append $(n,z_n,C,d_n)$ to $Q$ and set $z_{n+1}\gets d_n.\mathsf{state}$}
        \stepLine{1}{\textbf{if} $n\in F$: $(r_n,C)\gets\mathsf{PredictAndRefresh}_T(x_n,n,C)$}
        \stepLine{1}{\textbf{else if} $m_n=1$: $r_n\gets V(x_n,n,C)$}
        \stepLine{1}{\textbf{else}: $n\gets n+1$; \textbf{continue}}
        \stepLine{1}{$j\gets n$}
        \stepLine{1}{\textbf{if} $\mathsf{Accept}(d_n,r_n,u_n)$: $\mathsf{Commit}(Q)$}
        \stepLine{1}{\textbf{else}}
          \stepLine{2}{\textbf{for} $(k,z_k,C_k,d_k)\in Q_{<n}$ in order \textbf{do}}
            \stepLine{3}{$r_k\gets V(x_k,k,C_k)$}
            \stepLine{3}{\textbf{if} $\neg\mathsf{Accept}(d_k,r_k,u_k)$: $j\gets k$; \textbf{break}}
          \stepLine{2}{$z_{j+1}\gets\mathsf{RMCCorrect}(d_j,r_j)$ (restore the verifier's $h$ in Phase~2)}
          \stepLine{2}{$\mathsf{Commit}(Q_{<j},z_{j+1})$; discard successors of $j$}
        \stepLine{1}{\textbf{if} $j=S_1$: $h_{j+1}\gets r_j.\mathsf{hidden}$}
        \stepLine{1}{$Q\gets [\,],\quad n\gets j+1$}
      \stepLine{0}{\textbf{for} $n=S_2,\ldots,N-1$ \textbf{do} \hfill\textit{Phase~3}}
        \stepLine{1}{\textbf{if} $n\in F$: $(r,C)\gets\mathsf{PredictAndRefresh}_T(x_n,n,C)$}
        \stepLine{1}{\textbf{else if} $n=N-1$: $r\gets T(x_n,n).\mathsf{prediction}$}
        \stepLine{1}{\textbf{else}: $r\gets V(x_n,n,C)$}
        \stepLine{1}{$x_{n+1}\gets\mathsf{Sample}(x_n,r,\xi_n)$}
      \stepLine{0}{\textbf{return} $x_N$}
    \end{list}
    \smallskip\hrule
  \end{minipage}
\end{figure}

\begin{figure*}[t]
  \centering
  \includegraphics[width=\textwidth]{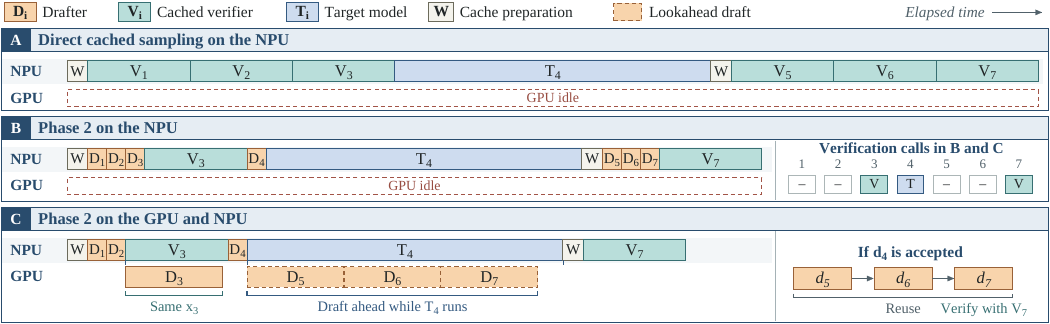}
  \caption{Direct cached sampling (A), NPU-only speculation (B), and GPU--NPU speculation (C).
    B and C share a Phase~2 mask.
    After $T_4$, their next cached verification is $V_7$, while the example in Fig.~\ref{fig:design-overview} uses $V_6$.
    Bar widths use a common scale based on representative graph times.
    Fig.~\ref{fig:soc-state-flow} details input preparation for $D_5$ and CPU verification of $d_4$.}
  \label{fig:design-pipeline}
\end{figure*}

Fig.~\ref{fig:verification-schedule-example} applies both rules to the same four steps.
In Phase~1, even the best two-check schedule exceeds the risk budget, so the policy selects three checks.
In Phase~2, the quota is two checks.
Verifying steps 2 and 4 leaves no adjacent skips and yields the highest score.
We combine the selections across refresh intervals into a request-specific mask before denoising.
At an ordinary step, $m_n=1$ schedules verification on the first visit.
The full target $T$ runs at every scheduled refresh, and recovery checks and revisits are outside the first-visit budget.
In Phase~3, the sampler switches to direct cached sampling.

\subsubsection{Verification with Feature Caching}
\label{sec:cached-verifier}

At selected verification steps between refreshes, the cached verifier $V$ computes a target prediction by running the prefix and suffix blocks on the current input.
It approximates the contribution of the intervening blocks with a residual.
The full target model $T$ refreshes the cache every $R$ steps, and offline profiling selects $R$ and the span of blocks to skip (Section~\ref{sec:profiling}).
For PixArt, we use P8S6, which runs the first eight and last six Transformer blocks and bypasses the middle 14.
Within the retained blocks, $V$ recomputes self-attention and the feed-forward network and reuses the cross-attention residual from the latest refresh.

At a refresh, the residual of the skipped blocks is their output minus their input.
For a span from block $\ell_1+1$ through block $\ell_2$, the residual at refresh step $b$ is $R_b=h_{\ell_2,b}-h_{\ell_1,b}$, where $h_{\ell,b}$ is the output of block $\ell$ at step $b$.
Given the two latest refresh steps $a<b$, the cache preparation graph $W$ linearly extrapolates the residual of the skipped blocks to step $n$.
The verifier adds this estimate to the current prefix output to form the input to the suffix:
\[
  \widehat R_n = R_b+\frac{n-b}{b-a}(R_b-R_a),\qquad
  \widehat h_{\ell_2,n} = h^V_{\ell_1,n}+\widehat R_n.
\]
When only one refresh residual is available, $W$ uses it directly.
In Fig.~\ref{fig:design-overview}, $W$ uses $R_a$ from the previous refresh and $R_4$ from $T_4$ to estimate the residual for $V_6$.

Verification uses the cache associated with the position being tested, including during recovery.
At a speculative cache refresh, one call to $T$ supplies the target prediction and updates the cache from the committed input, so the cache remains valid if the draft is rejected.

\subsubsection{Three-Phase Drafting Strategy}
\label{sec:denoising-phases}

Algorithm~\ref{alg:denoising} indexes steps in denoising order.
At $n=0$, $T$ computes the target prediction from $x_0$ and initializes the cache.
The sampler uses this prediction to draw $x_1$.

\noindent\textbf{Phase~1 ($1\leq n\leq S_1$).}
At DDPM timestep $t$ for step $n$, the sampler estimates noise from the current latent representation as
\[
  \hat\epsilon_A=\sqrt{1-\bar\alpha_t}\,x_n.
\]
The sampler uses this estimate to compute the proposal mean, then draws the draft with the step's sampling noise.
At $S_1$, $T$ verifies the last Phase~1 draft and refreshes the cache.
Its hidden state initializes $D$ after either acceptance or correction.

\noindent\textbf{Phase~2 ($S_1<n<S_2$).}
The prediction head $D$ follows the recurrent architecture of FREE~\cite{wen_free_2025}.
From the current latent representation and previous hidden state, it predicts noise and produces the next hidden state.

Both drafting phases use the same verification and recovery procedure.
The queue $Q$ stores each pending draft together with its input state and cache context.
At verification, $V$ provides the target prediction at ordinary steps and $T$ at refreshes.
The CPU accepts a draft $y$ when
\[
  \log u_n\leq\min\!\bigl(0,\log \pi_{\rm tgt}(y\mid x_n)-\log \pi_P(y\mid x_n)\bigr),
\]
where $\pi_P$ is the proposal transition density and $\pi_{\rm tgt}$ is the transition density induced by the target prediction.
On rejection, the CPU rechecks pending drafts in order, reusing the target prediction if it reaches the original rejection, then corrects the first rejected transition with reflection maximal coupling (RMC)~\cite{bortoli_accelerated_2025}, commits through that step, and discards later drafts.
In Phase~2, $D$ resumes from the corrected latent representation and the hidden state returned by the verifier.
Revisits reuse the mask, sampling noise, and acceptance draw at that step.

\noindent\textbf{Phase~3 ($n\geq S_2$).}
From $S_2$ onward, every ordinary step requires verification if drafting continues.
At $S_2$, $T$ computes a target prediction from the committed latent representation and refreshes the cache.
The sampler draws the next latent representation directly from this prediction and continues direct sampling with predictions from $V$ at ordinary steps and $T$ at refreshes and the final step.
We choose both boundaries offline (Section~\ref{sec:profiling}).

\subsection{Graph-Level GPU--NPU Co-Execution}
\label{sec:system}

Fig.~\ref{fig:design-overview} shows how the runtime executes all three denoising phases.
In Phase~2, the runtime schedules separate drafting and verification graphs across the GPU and NPU.

\subsubsection{Overlapping Drafting and Verification}
\label{sec:continuous-execution}

Fig.~\ref{fig:design-pipeline} includes direct cached sampling (A) for comparison.
NPU-only speculative decoding (B) and GPU--NPU speculative decoding (C) use the same first-visit verification mask and recovery rules.

At a verification step, the GPU can draft while the NPU computes the target prediction because both read the same latent representation and their other inputs are already available.
In Fig.~\ref{fig:design-pipeline}C, $D_3$ reads $x_3$ and the previous hidden state on the GPU, while $V_3$ reads the same $x_3$ and uses the existing cache on the NPU.
The CPU applies the acceptance test once it has both the draft sampled from $D_3$'s prediction and the target prediction from $V_3$.
If the GPU draft graph finishes first, the NPU verifier call determines when both predictions are ready.

Before each speculative cache refresh, the runtime verifies the draft at the last ordinary step using $V$ and resolves any pending drafts.
This commits the refresh input before $T$ runs, avoiding a rerun if an earlier draft is corrected.
In Fig.~\ref{fig:design-pipeline}C, the NPU runs $D_4$ and then $T_4$ on the committed latent representation $x_4$.
While $T_4$ runs, $D_5$ takes the unverified draft $d_4$ and the hidden state from $D_4$ as inputs.
If the CPU accepts $d_4$, the runtime can reuse the completed lookahead drafts and still verifies the steps selected by the mask.
If the CPU rejects $d_4$, the runtime discards those drafts and resumes from the corrected latent representation, using $T_4$'s target prediction for the correction and retaining its cache.

\subsubsection{Efficient Inter-Graph Communication}
\label{sec:inter-graph-communication}

\begin{figure}[t]
  \centering
  \includegraphics[width=\linewidth]{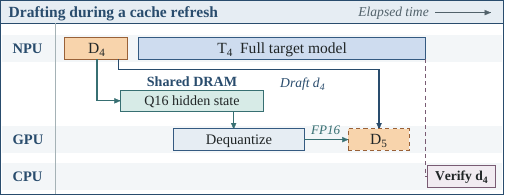}
  \caption{Preparing GPU draft inputs during a cache refresh.}
  \label{fig:soc-state-flow}
\end{figure}

Fig.~\ref{fig:soc-state-flow} shows how the GPU prepares the inputs to $D_5$ while $T_4$ runs on the NPU.
The runtime imports $D_4$'s output buffer in shared DRAM into OpenCL.
A GPU kernel reads the Q16 hidden state from that buffer and dequantizes it directly into $D_5$'s FP16 input buffer, avoiding a CPU readback between the two draft calls.

For consecutive NPU drafts that skip verification, we fuse DDPM sampling into the draft graph and bind its output buffers for the latent representation and hidden state directly to the next NPU graph.
When drafting returns to the NPU, the GPU quantizes the accepted draft's hidden state to Q16.
Both backends reuse per-step conditions stored in their respective formats.

\subsection{Offline Profiling}

\label{sec:profiling}

We use noise-prediction error and on-device timings to choose the block span to cache and the refresh interval (Section~\ref{sec:eval-setup}).
For each configuration, we use the deployed cached verifier $V$ to verify every ordinary step of each calibration request.
We record the RMC log acceptance probabilities on first visits, indexed by step for the DDPM noise estimate $A$ and by denoising-progress bin for the prediction head $D$.
In Phase~2, the configuration fixes the verification quota for each refresh interval.
For each request, the estimated rejection risks determine which steps to verify within these quotas (Section~\ref{sec:verification-positions}).

We set $S_2$ to the first cache refresh in the final region where every ordinary step requires verification if drafting continues.
At these ordinary steps, drafting requires both $D$ and $V$, whereas direct sampling uses the target prediction from $V$ alone.
At the boundary, we compare the remaining denoising time with and without drafting from the same committed state, including the switching cost.

To choose $S_1$ given $S_2$, we average the rejection probabilities for $A$ over ordinary steps and calibration requests within each refresh interval.
We consider only cache refresh steps, where $T$ supplies the hidden state that initializes $D$.
The search ends at the start of the first pair of consecutive intervals whose mean rejection probabilities both exceed twice the mean of the first two intervals.
For each eligible boundary, we use calibration replays and on-device timings to estimate the denoising time with $A$ through that boundary and $D$ up to $S_2$.
We select the earliest boundary whose estimated time differs from the minimum by at most one quarter of the duration of a warm $V$ call.

\section{Implementation and Evaluation}
\label{sec:evaluation}

\subsection{Implementation}
\label{sec:implementation}

We implement \mobidraft{} in the QNN backend of MNN-Diffusion.
The full target model, cached verifier, and cache preparation each run as a separate NPU graph.
Following the host-thread pinning used in ARM-CO-UP~\cite{aghapour_arm_co_up_2024}, we assign the GPU and NPU submission threads to separate CPU cores.
The prediction head concatenates each image token of the current latent representation with the corresponding token of the previous hidden state.
A linear projection maps each pair to the input width of a lightweight DiT block conditioned on the pooled text embedding and timestep.
We export the GPU and NPU draft graphs from the same trained weights and compare their noise predictions and hidden states on identical inputs before quantization.
On the GPU, the prediction head runs in FP16.
We implement selected token-wise projections as $1\times1$ convolutions~\cite{choi_squeezing_2023} on a two-dimensional grid, preserving the weights and token order.
On the NPU, we quantize the prediction head to 8-bit weights and 16-bit activations (W8A16).
For DDPM sampling~\cite{ho_ddpm_2020} at consecutive NPU steps that skip verification, the CPU supplies the sampling coefficients and random noise for the current step.
In one call, the draft graph retains the sampled draft in FP32 and writes its quantized form for the next NPU step.

\subsection{Experimental Setup}
\label{sec:eval-setup}

\noindent\textit{Platforms and models.}
On Snapdragon 8 Gen 3 (SM8650), we compare \mobidraft{} with all baselines across the ten PixArt-$\alpha$~\cite{chen_pixart_2024} and PixArt-$\Sigma$~\cite{chen_pixart_sigma_2024} configurations in Table~\ref{tab:eval-configurations}.
Two configurations use a classifier-free guidance (CFG)~\cite{ho_cfg_2021} scale of 1 to isolate single-branch execution.
We also run \mobidraft{} on the SM8750 in all ten configurations.

\begin{table}[!tb]
  \centering
  \caption{Models and sampling configurations used in the main experiments.}
  \label{tab:eval-configurations}
  \setlength{\tabcolsep}{3pt}
  \begin{tabular}{@{}cccc@{}}
    \toprule
    Model                            & Resolution     & Steps       & CFG \\
    \midrule
    PixArt-$\alpha$                  & $256\times256$ & 100/250/500 & 1.5 \\
    PixArt-$\Sigma$                  & $256\times256$ & 100/250/500 & 1.5 \\
    PixArt-$\Sigma$                  & $512\times512$ & 250/500     & 1.5 \\
    PixArt-$\alpha$, PixArt-$\Sigma$ & $256\times256$ & 100         & 1   \\
    \bottomrule
  \end{tabular}
\end{table}

\begin{table*}[t]
  \centering
  \caption{SM8650 denoising time at $256\times256$ (s/image). Column labels give denoising steps/CFG scale.}
  \footnotesize
  \setlength{\tabcolsep}{1pt}
  \newcommand{\timing}[2]{\textbf{#1}\,{\scriptsize (#2$\times$)}}
  \begin{tabular*}{0.96\linewidth}{@{\extracolsep{\fill}}ll*{8}{c}@{}}
    \toprule
     & & \multicolumn{4}{c}{PixArt-$\alpha$ ($256\times256$)} & \multicolumn{4}{c}{PixArt-$\Sigma$ ($256\times256$)} \\
    \cmidrule(lr){3-6}\cmidrule(l){7-10}
    Framework            & Method      &   100/1 & 100/1.5 & 250/1.5 & 500/1.5   &   100/1 & 100/1.5 & 250/1.5 & 500/1.5 \\
    \midrule
    MNN-Diffusion        & Target-only &    5.69 &   12.84 &   22.23 &   44.26   &    6.87 &   11.24 &   22.17 &   42.83 \\
                         & FREE        &   10.84 &   21.40 &   44.77 &   78.28   &   11.80 &   17.12 &   33.14 &   59.51 \\
                         & DBCache     &    6.60 &   12.77 &   20.23 &   35.84   &    4.95 &    9.84 &   20.25 &   31.22 \\
                         & DiCache     &    4.52 &    8.29 &   16.32 &   27.94   & \underline{4.34} & \underline{8.24} & \underline{15.28} & \underline{24.87} \\
    \midrule
    ONNX Runtime         & Target-only &    4.61 &    9.24 &   22.75 &   45.47   &    4.57 &    9.03 &   22.84 &   45.66 \\
                         & FREE        &    9.90 &   19.92 &   41.77 &   76.33   &    8.02 &   16.63 &   36.01 &   61.23 \\
                         & DBCache     &    5.20 &   10.27 &   21.25 &   31.84   &    5.13 &   10.19 &   21.99 &   32.19 \\
                         & DiCache     & \underline{4.09} & \underline{8.22} & \underline{14.94} & \underline{26.35}   &    4.40 &    8.72 &   17.09 &   26.88 \\
    \midrule
    stable-diffusion.cpp & Target-only &   29.93 &   51.42 &  130.43 &  257.65   &   26.11 &   51.44 &  128.50 &  256.95 \\
                         & FREE        &   46.56 &   84.27 &  188.59 &  333.51   &   42.47 &   88.98 &  184.71 &  337.51 \\
                         & DBCache     &   34.93 &   53.97 &  109.95 &  163.38   &   28.21 &   55.51 &  118.61 &  168.62 \\
                         & DiCache     &   23.65 &   43.16 &   74.19 &  130.02   &   22.81 &   45.10 &   89.97 &  134.07 \\
    \midrule
    \mobidraft{}         & NPU only    &    2.48 &    5.01 &    8.98 &   16.95   &    2.41 &    4.92 &    9.49 &   18.28 \\
                         & NPU+GPU
      & \timing{2.47}{1.66} & \timing{4.90}{1.68} & \timing{8.69}{1.72} & \timing{16.32}{1.61}
      & \timing{2.32}{1.87} & \timing{4.72}{1.75} & \timing{8.86}{1.72} & \timing{17.40}{1.43} \\
    \bottomrule
  \end{tabular*}
  \label{tab:main-denoising}
\end{table*}

\noindent\textit{Baselines.}
On the SM8650, we run Target-only, FREE~\cite{wen_free_2025}, DBCache~\cite{cache_dit_dbcache_design}, and DiCache~\cite{bu_dicache_2026} on all three engines, MNN-Diffusion~\cite{alibaba_mnn_diffusion} (QNN), ONNX Runtime (QNN EP~\cite{ort_qnn_ep}), and stable-diffusion.cpp~\cite{leejet_stable_diffusion_cpp} (HTP).
We compare these baselines with \mobidraft{} running on the NPU alone or on the NPU and GPU together.
MNN-Diffusion and ONNX Runtime reuse compatible graph output buffers to avoid copying hidden states through the CPU, while DBCache and DiCache in stable-diffusion.cpp keep cached tensors in accelerator memory and read only scalars on the CPU.
A separate ablation compares \mobidraft{} with direct cached sampling on the NPU.

\noindent\textit{Cache configuration.}
In all ten configurations, the P8S6 verifier recomputes the first eight and last six blocks and reuses the cached residual for the intervening blocks.
The refresh interval is four steps for all 100-step runs, twelve for the 250- and 500-step PixArt-$\alpha$ runs, and eight for the remaining PixArt-$\Sigma$ runs.
Both \mobidraft{} modes use the same first-visit selection and recovery rules.
We use $\rho=0.10$ for Phase~1 in all configurations.

\noindent\textit{Latency.}
After warm-up, we measure each method's mean denoising time on the device in seconds per image.
Timing starts with condition preparation and ends after the last DDPM step.
This interval counts overlapping work once and excludes text encoding and VAE decoding.
We compute speedup by dividing the baseline's mean denoising time by that of \mobidraft{} on the same device under the same configuration.
The speedups in Table~\ref{tab:main-denoising} use the fastest baseline in each column.

\noindent\textit{Generation Quality.}
For each of the eight configurations at CFG~1.5, all five methods generate images in the cloud with simulated W8A16 using the same 5,000 COCO~\cite{lin_coco_2014} prompts and seeds.
FID-5K~\cite{heusel_fid_2017} and Kernel Inception Distance (KID)~\cite{binkowski_kid_2018} compare features extracted by clean-fid~\cite{parmar_clean_fid_2022} from generated images and the COCO val2017 reference images.
For CLIPScore~\cite{hessel_clipscore_2021}, we use OpenAI CLIP ViT-B/32 and report 100 times the mean image--text cosine similarity after setting negative similarities to zero.
Coverage~\cite{naeem_density_coverage_2020} measures the fraction of reference feature neighborhoods containing at least one generated feature.
For a given request, \mobidraft{} uses the same first-visit verification mask and recovery rules in the cloud and on the device.

\begin{figure}[!t]
  \centering
  \includegraphics[width=0.90\linewidth]{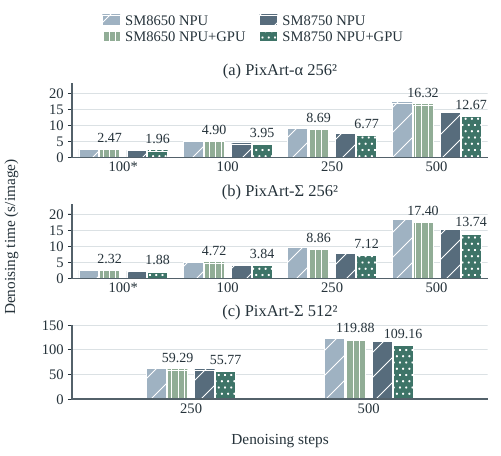}
  \caption{\mobidraft{} denoising time on the SM8650 and SM8750.
    Asterisks mark CFG~1.
    All other runs use CFG~1.5.}
  \label{fig:cross-device-latency}
\end{figure}

\subsection{Denoising Performance}
\label{sec:eval-performance}

\begin{figure}[!t]
  \centering
  \includegraphics[width=0.93\linewidth]{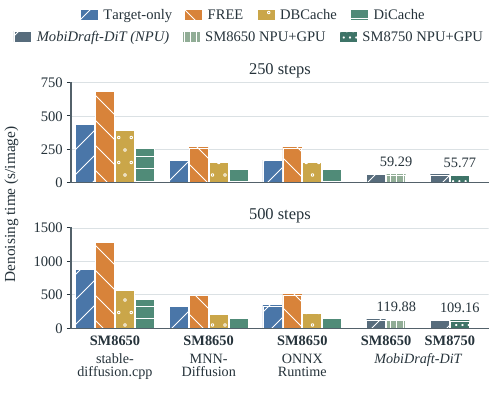}
  \caption{PixArt-$\Sigma$ denoising time at $512\times512$ (CFG~1.5).}
  \label{fig:main-denoising}
\end{figure}

\begin{itemize}
  \item On the SM8650, GPU--NPU \mobidraft{} has the lowest mean denoising time in all ten configurations and is $1.87\times$--$2.96\times$ as fast as Target-only in MNN-Diffusion and ONNX Runtime (Table~\ref{tab:main-denoising} and Fig.~\ref{fig:main-denoising}).
    FREE is slower than Target-only on all three engines.
    In the profiled deployment, it runs the target model for every draft (Fig.~\ref{fig:intro-challenges}).

  \item DiCache is the fastest SM8650 baseline in every configuration, on ONNX Runtime for PixArt-$\alpha$ and on MNN-Diffusion for PixArt-$\Sigma$.
    GPU--NPU \mobidraft{} is $1.35\times$--$1.87\times$ as fast as the best baseline for each configuration.

  \item NPU-only \mobidraft{} already outperforms the fastest baseline in every SM8650 configuration.
    Adding the GPU reduces denoising time by a further 0.6--6.7\% at $256\times256$ on the SM8650 and by 4.0--9.4\% across all ten SM8750 configurations.

  \item At $256\times256$, GPU--NPU \mobidraft{} takes 18.5--22.4\% less time on the SM8750 than on the SM8650 (Fig.~\ref{fig:cross-device-latency}).
    For 500-step PixArt-$\alpha$ at CFG~1.5, denoising takes 12.67\,s per image on the SM8750 and 16.32\,s on the SM8650.

  \item For PixArt-$\Sigma$ at $512\times512$, GPU--NPU \mobidraft{} takes 59.29 and 119.88\,s per image on the SM8650 at 250 and 500 steps, respectively, giving $1.65\times$ and $1.35\times$ speedups over the fastest baseline, MNN-Diffusion's DiCache (Fig.~\ref{fig:main-denoising}).
    The corresponding SM8750 times are 55.77 and 109.16\,s.
    The 500-step results use different verifier builds across devices and between the two SM8650 modes.
\end{itemize}

\subsection{Generation Quality}
\label{sec:eval-quality}

\begin{figure}[!t]
  \centering
  \includegraphics[width=\linewidth]{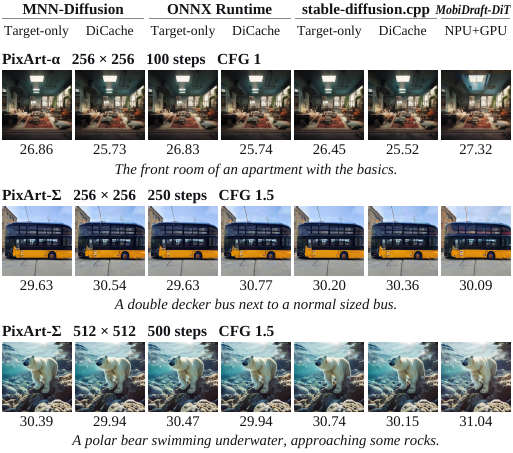}
  \caption{PixArt samples on Snapdragon 8 Gen 3.
    Each row uses the same prompt and seed across all seven paths.
    Numbers below the images give CLIPScore.}
  \label{fig:quality-samples}
\end{figure}

\noindent\textit{On-device samples.}
Across the three examples in Fig.~\ref{fig:quality-samples}, \mobidraft{} and the three Target-only implementations generate images with similar subjects and layouts.
For example, the polar bear appears in a similar position among the rocks, though the angle of its head varies.

\begin{figure}[!t]
  \centering
  \includegraphics[width=\linewidth]{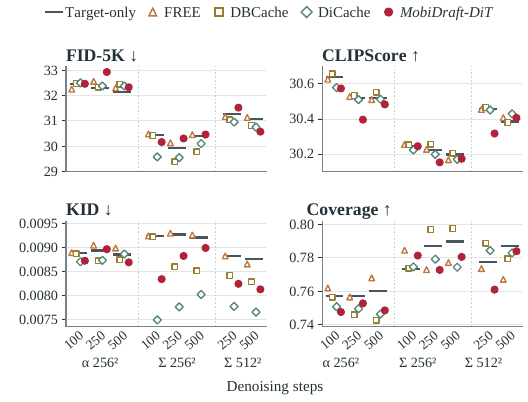}
  \caption{COCO 5K quality at CFG~1.5.
    Gray dashes mark Target-only scores.
    Arrows indicate whether higher or lower values are better.}
  \label{fig:quality-scores}
\end{figure}

\noindent\textit{Quality on COCO 5K.}
Across the eight configurations evaluated with simulated W8A16, the mean absolute differences between \mobidraft{} and Target-only are 0.29 for FID-5K and 0.06 points for CLIPScore (Fig.~\ref{fig:quality-scores}).
Coverage differs by at most 1.64 percentage points, and \mobidraft{} has lower KID than Target-only in seven of the eight configurations.
For 500-step PixArt-$\Sigma$ at $512\times512$, \mobidraft{} achieves the lowest FID-5K among the five methods (30.57 versus 31.08 for Target-only).

\subsection{Algorithm Ablations}
\label{sec:eval-strategy}

\begin{figure}[tbp]
  \centering
  \includegraphics[trim=0 1bp 0 16bp,clip,width=0.97\linewidth]{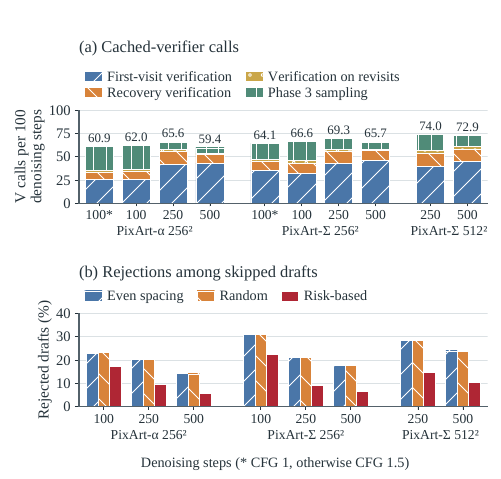}
  \caption{(a) Cached-verifier calls per 100 denoising steps (ten on-device inputs per configuration). (b) Fraction of skipped drafts rejected when every ordinary step is verified using $V$ at CFG~1.5.
    Random selection averages over all feasible masks with equal probability.}
  \label{fig:verification-policy}
\end{figure}

\noindent\textit{What accounts for cached-verifier calls?}
For 500-step PixArt-$\alpha$ on the SM8650 NPU, the cached verifier $V$ runs an average of 59.4 times per 100 denoising steps (Fig.~\ref{fig:verification-policy}a).
First-visit verification accounts for 42.4 of these calls and recovery for 10.2.
The remaining calls serve revisits and direct cached sampling in Phase~3.

\noindent\textit{Which drafts need verification?}
For 1,000 held-out prompts per configuration, we verify the draft at every ordinary step using $V$ and record whether it is accepted.
With the same verification quota per refresh interval, we identify the drafts each policy marks to skip.
We then use the recorded outcomes to compute the fraction of those drafts that the verifier rejects.
Each policy verifies the last ordinary draft before a refresh and skips at most two consecutive drafts.
Risk-based selection gives the lowest fraction in all eight configurations (Fig.~\ref{fig:verification-policy}b).
For 500-step PixArt-$\alpha$, the fractions are 5.63\% for risk-based selection, 14.19\% for even spacing, and 14.10\% for random selection.

\noindent\textit{Can drafting speed up denoising with feature caching?}
On the SM8650 NPU, 500-step PixArt-$\alpha$ at CFG~1.5 takes 18.32\,s per image with direct cached sampling.
With the same cache layout, refresh interval, and inputs, drafting takes 21.96\,s when $V$ verifies every ordinary step before the tail.
Selective verification reduces $V$ calls from 457 to 297 per image and denoising time to 16.76\,s, 8.5\% less than the time required for direct cached sampling.

\noindent\textit{When should the drafter run?}
Using the prediction head in Phase~1 or continuing to draft and verify through the tail increases denoising time in all three configurations (Table~\ref{tab:phase-ablation}).
For PixArt-$\Sigma$ at $512\times512$, the profiled schedule takes 126.77\,s per image.
Using the prediction head from the start takes 134.33\,s, while drafting through the tail takes 129.81\,s.

\begin{table}[!tb]
  \centering
  \footnotesize
  \setlength{\tabcolsep}{2pt}
  \caption{Denoising time (s/image) for the three drafting policies on the SM8650 NPU.
    Each row uses the same nine timed inputs, 500 steps and CFG~1.5.}
  \label{tab:phase-ablation}
  \begin{tabular*}{\linewidth}{@{\extracolsep{\fill}}lrrr@{}}
    \toprule
    PixArt                   & \mobidraft{} & Drafter in Phase~1 & Draft in tail \\
    \midrule
    $\alpha$, $256\times256$ & 16.76        & 17.73              & 17.14         \\
    $\Sigma$, $256\times256$ & 18.48        & 19.68              & 18.79         \\
    $\Sigma$, $512\times512$ & 126.77       & 134.33             & 129.81        \\
    \bottomrule
  \end{tabular*}
\end{table}

\subsection{System Ablations}
\label{sec:eval-ablation}

\begin{figure}[!t]
  \centering
  \includegraphics[width=\linewidth]{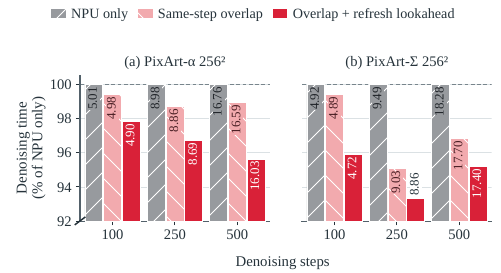}
  \caption{GPU drafting on the SM8650 at $256\times256$ and CFG~1.5.
    Bar heights show denoising time relative to NPU-only execution.
    Labels give mean seconds per image.}
  \label{fig:runtime-overlap}
\end{figure}

\noindent\textit{How much time does GPU drafting save?}
Fig.~\ref{fig:runtime-overlap} compares three schedules that use the same inputs and verifier build for each configuration.
Overlapping GPU drafting with NPU verification at the same step reduces mean denoising time by 0.56--4.90\% relative to NPU-only execution.
When the GPU also drafts ahead during NPU cache refreshes, all six configurations improve further, bringing the total reduction to 2.16--6.68\%.

\noindent\textit{Shared buffers and condition preparation.}
With an earlier 500-step PixArt-$\alpha$ schedule at CFG~1, shared buffers eliminate 129\,ms of CPU readback time for hidden states.
The runs with and without shared buffers produce the same final latent representation.
In a separate comparison over four warm requests per mode, preparing per-step conditions in advance reduces mean denoising time, including preparation, from 9.01 to 8.72\,s per image.

\subsection{Energy at Rated Adapter Power}
\label{sec:eval-energy}

\begin{figure}[!tb]
  \centering
  \includegraphics[width=0.94\linewidth]{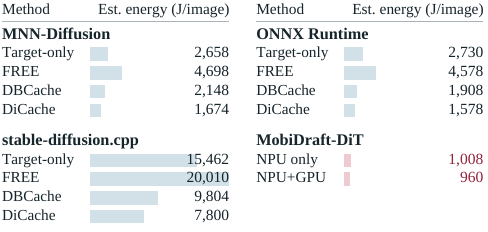}
  \caption{PixArt-$\alpha$ energy estimates on the SM8650 ($256^2$, 500 steps, CFG~1.5).
    Timings come from the main experiment for baselines and nine matched ablation inputs for \mobidraft{}.}
  \label{fig:equal-power-energy}
\end{figure}

Multiplying mean denoising time by the adapter's 60\,W rating gives 960\,J/image for GPU--NPU \mobidraft{} and 1,578 for DiCache in ONNX Runtime (Fig.~\ref{fig:equal-power-energy}).

\section{Related Work}
\label{sec:related-work}

\noindent\textbf{Speculative sampling for diffusion models.}
Speculative decoding~\cite{leviathan_speculative_2023} accelerates autoregressive Transformer inference.
Speculative sampling for continuous diffusion states~\cite{bortoli_accelerated_2025} preserves the target sampling distribution.
Block verification~\cite{soen_block_2026} verifies groups of drafts jointly, and speculative draft trees~\cite{bullo_trees_2026} explore alternative continuations.
Across multiple GPUs, ParaStep~\cite{wang_parastep_2025} exploits similarities between adjacent denoising steps to parallelize diffusion inference.
For DiTs, FREE~\cite{wen_free_2025} introduces the recurrent drafting interface that \mobidraft{} uses in Phase~2.
FREE's relaxed variant adjusts a draft's acceptance probability based on prediction uncertainty.
ASDSV~\cite{zhou_asdsv_2025} uses target predictions at the first and last steps to verify each draft group.
For each request, \mobidraft{} uses the estimated rejection risk at each ordinary step to select which drafts to verify on the first visit.

\noindent\textbf{Feature caching for diffusion inference.}
Learning-to-Cache~\cite{ma_learning_to_cache_2024} learns which layers to reuse, and $\Delta$-DiT~\cite{chen_delta_dit_2024} varies which blocks it caches over denoising.
ToCa~\cite{zou_toca_2025} selects features at token granularity, and SpecDiff~\cite{pan_specdiff_2026} uses self-speculation to select tokens for recomputation.
DiCache~\cite{bu_dicache_2026} uses changes in shallow features to decide when to reuse cached features.
TeaCache~\cite{liu_teacache_2025} uses timestep embeddings to guide this decision, and TaylorSeer~\cite{liu_taylorseers_2025} predicts features at later steps from earlier evaluations.
DBCache~\cite{cache_dit_dbcache_design} lets users choose how many leading and trailing blocks to recompute.
In direct cached sampling, the sampler uses the noise prediction to update the latent representation.
At selected ordinary steps during drafting, \mobidraft{} verifies the draft against a target prediction computed with cached residuals and only a subset of the target model's blocks.

\noindent\textbf{Generative inference on mobile SoCs.}
SnapFusion~\cite{li_snapfusion_2023} and MobileDiffusion~\cite{zhao_mobilediffusion_2024} accelerate U-Net denoising on mobile devices.
CoDL~\cite{jia_codl_2022} runs mobile inference across the CPU and GPU, and Band~\cite{jeong_band_2022} schedules subgraphs from multiple models across mobile processors.
For on-device LLMs, HeteroInfer~\cite{chen_characterizing_2025} assigns operators to the GPU or NPU based on tensor shapes and memory access patterns.
On Snapdragon 8 Gen 3, MiniCPM-V~\cite{yao_minicpmv_2025} runs its vision encoder on the NPU through QNN and its language model through llama.cpp.
On mobile NPUs, llm.npu~\cite{xu_fast_2025} addresses fixed-shape execution, and LLM test-time scaling~\cite{hao_scaling_2026} exploits underused matrix units. sd.npu~\cite{chen_sdnpu_2025} combines speculative decoding with scheduling the transition between prefill and decoding graphs on the NPU.
Sereno~\cite{xin_sereno_2026} uses speculative decoding to free memory bandwidth for foreground applications.
At a verification step in Phase~2 of \mobidraft{}, the GPU drafts from the current latent representation while the NPU computes the target prediction from that same input.
During a full-model refresh on the NPU, the GPU can draft subsequent steps before the CPU accepts or rejects the current draft.

\section{Conclusion}
\label{sec:conclusion}

\mobidraft{} accelerated DiT denoising on mobile SoCs through Lightweight Verification for Three-Phase Denoising and Graph-Level GPU--NPU Co-Execution.
It used rejection risk to select drafts for verification, reused cached residuals to skip intermediate blocks, and overlapped GPU drafting with NPU verification.
Across ten PixArt configurations on the SM8650, it achieved $1.35\times$--$1.87\times$ speedups over the fastest baseline for each configuration.
On COCO, its FID-5K and CLIPScore remained close to those of Target-only.

\section*{AI Use Statement}
Generative AI tools were used for language editing, structural revision, and literature cross-checking.
No experimental values were generated by these tools.
The authors reviewed the final text and take responsibility for its content.

\bibliographystyle{IEEEtran}
\bibliography{references}

\end{document}